\documentclass[aps,prd,reprint,nofootinbib,superscriptaddress,floatfix]{revtex4-2}
\usepackage[T1]{fontenc}
\usepackage{lmodern,amsmath,amssymb,graphicx,booktabs,microtype,xcolor}
\definecolor{inklink}{HTML}{115B79}
\usepackage[colorlinks=true,citecolor=inklink,urlcolor=inklink,linkcolor=inklink]{hyperref}

\newcommand{\dd}{\boldsymbol d}
\newcommand{\mm}{\boldsymbol m}
\newcommand{\nh}{\hat{\boldsymbol n}}
\newcommand{\uh}{\hat{\boldsymbol v}_{\rm CMB}}
\newcommand{\ax}{\hat{\boldsymbol a}}
\newcommand{\ex}{\hat{\boldsymbol e}}
\newcommand{\wone}{\ensuremath{W1}}
\newcommand{\wtwo}{\ensuremath{W2}}
\newcommand{\colr}{\ensuremath{W1-W2}}
\newcommand{\degree}{^{\circ}}
\newcommand{\nside}{\ensuremath{N_{\rm side}}}
\newcommand{\pp}{\ensuremath{\,\mathrm{pp}}}
\newcommand{\mmag}{\ensuremath{\,\mathrm{mmag}}}
\newcommand{\eq}{eq}

\newcommand{\fig}{fig}
\newcommand{\figs}{figs}
\newcommand{\sect}{section}
\newcommand{\sects}{sections}
\newcommand{\Sect}{Section}
\newcommand{\tab}{table}
\newcommand{\tabs}{tables}

\begin{document}

\title{Photometric Selection and the Color Dependence of the Cosmic Quasar Dipole}

\author{Ananya Mukherjee}
\email{amukherjee8@bwh.harvard.edu}
\affiliation{Brigham and Women's Hospital, Boston, Massachusetts 02115, USA}

\author{Sayantan Bhattacharya}
\email{sayantan.bhattacharya@tifr.res.in}
\affiliation{Department of Astronomy and Astrophysics, Tata Institute of Fundamental Research, Mumbai 400005, India}

\date{December 31, 2026}

\begin{abstract}
Quasar counts from CatWISE2020 show a dipole roughly twice as large as expected from Solar System motion relative to the cosmic microwave background, and this dipole changes with infrared color, $\colr$. On 132,349 shared DESI quasars, the CatWISE2020 (${\rm C}$) minus Legacy Surveys (${\rm L}$) red-fraction dipole ($\colr\geq1.10$) differs by $+3.86\pm0.69$ percentage points ($\mathrm{pp}$) along the color-trend axis, with $+2.00\pm0.44\pp$ along the Galactic anticenter after excluding DESI quasar matches from shared infrared candidates. The dipole predicted from DESI quasar photometric offsets lies $45\degree\pm15\degree$ from the observed excess but projects to $+0.96\pm0.21\pp$ along it, close to the measured $0.95\pm0.27\%$. Directly reselecting the optically matched infrared sample across $14{,}461\,\mathrm{deg}^2$, however, gives a ${\rm C}-{\rm L}$ projection along the excess of only $+0.07\pm0.14\pp$ ($+1.69\pm0.34\%$ versus $+1.62\pm0.38\%$; $+0.82\pm0.46\%$ and $+0.64\pm0.49\%$ with foreground and depth templates). Making \wone\ fainter by $10\mmag$ raises infrared counts by $1.28\pm0.02\%$ but lowers DESI quasar counts by $0.40\pm0.04\%$, so spectroscopic calibrations can give the wrong sign. Switching WISE reductions alters color dipoles without removing the baseline excess, motivating independent calibration with deeper space-based infrared surveys.
\end{abstract}

\maketitle
\renewcommand{\topfraction}{0.90}
\renewcommand{\bottomfraction}{0.82}
\renewcommand{\textfraction}{0.07}
\renewcommand{\floatpagefraction}{0.75}
\renewcommand{\dbltopfraction}{0.90}

\section{Introduction}
\label{sec:intro}

Motion of the Solar System relative to distant matter produces a kinematic dipole in galaxy and quasar counts through relativistic aberration and Doppler boosting~\cite{ellis}. In all-sky mid-infrared quasar catalogs from CatWISE2020~\cite{marocco}, based on Wide-field Infrared Survey Explorer (WISE) imaging, the observed count dipole is roughly twice the cosmic microwave background (CMB) kinematic expectation~\cite{secrest,planck,secrest2022,dam,secrest2025}. Recent studies differ on its significance: mask-induced multipole coupling can allow CMB consistency~\cite{abghari}, and CatWISE and Quaia significances span $\sim1\sigma$--$3\sigma$ across selection models~\cite{williams}, whereas lognormal simulations find $3.3$--$3.6\sigma$~\cite{bashir}, real-space multipole analyses confirm the excess without octupole leakage~\cite{vonhausegger}, and position-dependent scatter induces Eddington bias~\cite{oayda} raising simulated tension with \textit{Planck} from $5.7\sigma$ to $6.7\sigma$~\cite{land}. Dark Energy Spectroscopic Instrument (DESI) DR1 quasar redshift dipoles give $444\pm204\,{\rm km\,s^{-1}}$~\cite{chen}.

Infrared color offers a direct probe of selection effects. Panwar et al.~\cite{panwar} split CatWISE2020 quasars by $\colr$, finding that redder quasars ($\colr>1.1$) show a larger dipole toward the Galactic anticenter with possible Galactic contamination, whereas bluer quasars ($\colr<1.1$) align closer to the CMB dipole. Color splits alter both redshift distributions and boundary sensitivity~\cite{takeuchiSel,leeWISE}: under a faint magnitude limit ($\wone\leq16.4$) and lower color cut ($\colr\geq0.80$), fainter \wone\ reddens $\colr$ to admit bluer sources while pushing faint sources out, shifting color ratios and counts differently.

\begin{figure*}[!t]
\centering
\includegraphics[width=\textwidth]{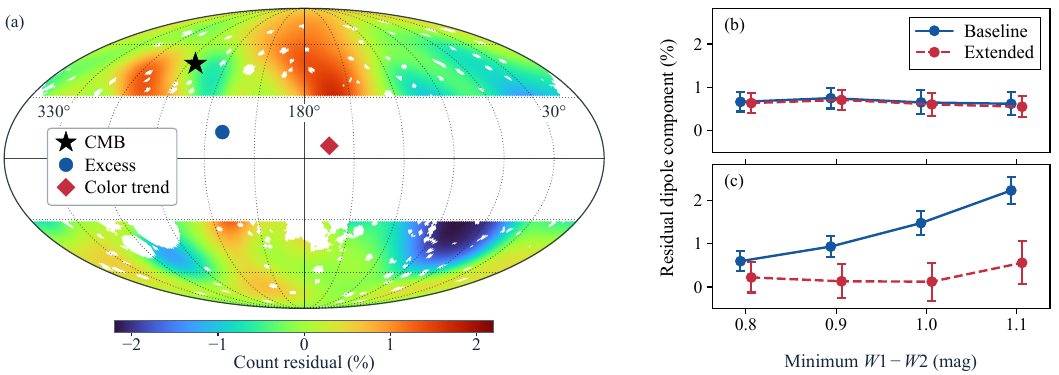}
\caption{\label{fig:cuts}Sky geometry and color dependence of the CatWISE2020 count-dipole residual (\sect~\ref{sec:counts}). (a)~Galactic Mollweide map of the baseline count residual across the masked $44.3\%$ sky (smoothing counts and excess-free baseline predictions separately with a $10\degree$ Gaussian $\sigma$ before taking their ratio), marking the CMB dipole $\uh$ (black star), count-excess axis $\ex$ (blue circle), and color-trend axis $\ax$ (red diamond). (b),(c)~Residual projections across nested $\colr$ cuts at $\wone\leq16.4$ along (b)~the CMB dipole and (c)~the Galactic anticenter ($86.0\degree$ apart) for baseline (blue) and extended (red) fits.}
\end{figure*}

In this paper, we isolate the role of WISE photometry by comparing CatWISE2020 with forced WISE photometry (fluxes fitted at optical positions) from the DESI Legacy Imaging Surveys~DR9~\cite{dey} across DESI~DR1 quasars~\cite{ross,desi,chaussidon} and $4.50\times10^6$ pre-cut infrared detections over $14{,}461\,\mathrm{deg}^2$. \Sect~\ref{sec:counts} describes the data, masks, and estimators; \sect~\ref{sec:results} presents fixed-source color tests, reselections, and count dipoles predicted from $(\Delta\wone,\Delta\wtwo)$ offsets; and \sect~\ref{sec:discussion} discusses cosmological implications, with derivations and validation tables in the Supplemental Material (\sects~\ref{sec:s1}--\ref{sec:s3}).

\section{Data and Methods}
\label{sec:counts}

CatWISE2020 (hereafter ${\rm C}$) uses WISE and NEOWISE observations from January 2010 through December 2018 via point-spread function (PSF) fitting on stacked infrared images~\cite{marocco}. The DESI Legacy Imaging Surveys~DR9 (hereafter ${\rm L}$) fit forced WISE fluxes at optical source positions on stacked imaging through December 2019~\cite{dey}. Sharing most exposures, the reductions differ in deblending, background estimation, and one extra year of NEOWISE coverage in ${\rm L}$, probing sensitivity to photometric processing and epoch coverage (including quasar variability) rather than absolute flux errors.

We denote the standard Vega selection ($9\leq\wone\leq16.4$, $\colr\geq0.80$~\cite{secrest}) by $T$ [\fig.~\ref{fig:bound}(a)] and its red subset ($\colr\geq1.10$) by $H$. We apply native Galactic dust corrections (\textit{Planck} in ${\rm C}$~\cite{dust} and Schlegel--Finkbeiner--Davis in ${\rm L}$~\cite{sfd}) to reproduce catalog selections, and common \textit{Planck} extinction for direct magnitude and shared-area infrared comparisons (\sect~\ref{sec:s1}). Inside our mask, DESI~DR1 ($0.8<z<3.5$~\cite{ross,desi}, targeted partly with WISE~\cite{chaussidon}) contains $973{,}907$ confirmed quasars: $146{,}955$ pass $T$ in ${\rm C}$, $143{,}675$ in ${\rm L}$, and $132{,}349$ in both.

Masking the CatWISE2020 sample~\cite{secrest} to Galactic latitudes $|b|>30.85\degree$, reddening $E(B-V)\leq0.15$~\cite{sfd}, and padded bright-source and galaxy exclusions retains $21{,}792$ Galactic HEALPix pixels~\cite{healpix} at $\nside=64$ ($44.3\%$ of the sky; $1{,}231{,}874$ candidates in $T$, $495{,}457$ in $H$). Modeling small fractional dipole modulations $1+\nh_p\cdot\dd$ via a Poisson log-linear likelihood~\cite{dam,williams}, the expected count $\mu_{jp}$ for $j\in\{T,H\}$ in pixel $p$ satisfies
\begin{equation}
 \ln\mu_{jp}={\boldsymbol x}_p^{\mathsf T}\boldsymbol\eta_j
 +\nh_p\cdot(K_j\uh+\dd_j),
 \label{eq:counts}
\end{equation}
where ${\boldsymbol x}_p$ is the systematic-template vector with weights $\boldsymbol\eta_j$, $\nh_p$ and $\uh$~\cite{planck} are the pixel and CMB dipole unit vectors, $K_j$ is the kinematic dipole amplitude~\cite{ellis}, and $\dd_j$ is the residual three-dimensional dipole. Fractional amplitudes $|\dd|$ are in percent~\cite{ellis,secrest,dam} and differences in percentage points ($\mathrm{pp}$; measuring relative modulations $100\boldsymbol g$ for conditional fractions, \sect~\ref{sec:s1}). Three-vector tests evaluate $\chi^2=\boldsymbol v^{\mathsf T}\mathbf{V}^{-1}\boldsymbol v$ with spatial block-jackknife covariance $\mathbf{V}$ across $112$ occupied $\nside=4$ blocks ($101$ shared DR9 blocks; $74$ DESI block-influence vectors). A \emph{baseline fit} includes an intercept and absolute ecliptic latitude in ${\boldsymbol x}_p$; an \emph{extended fit} adds $E(B-V)$, log \textit{Gaia}~DR4 stellar density~\cite{mukherjee2026,gaia}, and smoothed five-year unWISE \wone\ and \wtwo\ noise maps~\cite{unwise,meisner2019}.

For $T$, $K_T=0.702\%$, leaving a baseline excess of $0.95\pm0.27\%$ toward Galactic $(l,b)=(229.9\degree,12.8\degree)$ [$\chi^2=12.40$, $p=0.0061$, $2.74\sigma$ before cosmic variance; \fig.~\ref{fig:cuts}(a)] and $0.66\pm0.25\%$ toward $(242.8\degree,42.9\degree)$ ($\chi^2=11.38$) extended. Tightening $\colr$ from $0.80$ to $1.10$ leaves the CMB projection flat [$-0.04\pm0.18\pp$ baseline, $-0.08\pm0.16\pp$ extended; \fig.~\ref{fig:cuts}(b)] while raising the Galactic anticenter projection by $+1.63\pm0.27\pp$ at baseline versus $+0.34\pm0.39\pp$ extended [\fig.~\ref{fig:cuts}(c)]. From the baseline fit we fix two unit axes ($64.4\degree$ apart) shown in \fig.~\ref{fig:cuts}(a): the color-trend anisotropy axis $\ax=(\dd_H-\dd_T)/|\dd_H-\dd_T|=(164.8\degree,6.2\degree)$ and the count-excess axis $\ex=\dd_T/|\dd_T|=(229.9\degree,12.8\degree)$. Matching within $1.5''$ to Quaia~\cite{quaia} shifts the match fraction from $39\%$ ($T$) to $51\%$ ($H$) and median redshift from $1.25$ to $1.40$, motivating a fixed-object test.

\section{Results}
\label{sec:results}

We separate color shifts on fixed objects from boundary migration in three steps: \sect~\ref{sec:res_color} isolates the color dipole on shared DESI quasars, \sect~\ref{sec:res_select} reselects samples across DESI and $14{,}461\,\mathrm{deg}^2$ of infrared data, and \sect~\ref{sec:res_direct} predicts count dipoles from measured $(\Delta\wone,\Delta\wtwo)$ offsets.

\begin{table}[!b]
\caption{\label{tab:paired}Paired ${\rm C}-{\rm L}$ difference in the red-fraction dipole along $\ax$ for fixed DESI quasars ($\mathrm{pp}$; \sect~\ref{sec:res_color}), under native extinction. Band terms sum to the total before rounding; joint DECam ($109{,}294$ quasars) gives $+4.11\pm0.76\pp$.}
\centering
\small
{\setlength{\tabcolsep}{2.3pt}
\begin{tabular*}{\columnwidth}{@{\extracolsep{\fill}}lrrr@{}}
\toprule
Sample ($N$) & Total & From $\wone$ & From $\wtwo$\\
\midrule
Full ($132{,}349$) & $+3.86\pm0.69$ & $+4.05\pm0.74$ & $-0.19\pm0.52$\\
DECam N ($60{,}760$) & $+3.26\pm1.11$ & $+1.61\pm1.35$ & $+1.65\pm0.68$\\
DECam S ($48{,}534$) & $+3.41\pm1.12$ & $+4.80\pm0.85$ & $-1.39\pm0.73$\\
Full, extended & $+3.43\pm0.78$ & $+3.68\pm0.75$ & $-0.25\pm0.46$\\
\bottomrule
\end{tabular*}}
\end{table}

\subsection{Color dipole on fixed quasars}
\label{sec:res_color}
\begin{figure}[!b]
\centering
\includegraphics[width=0.92\columnwidth]{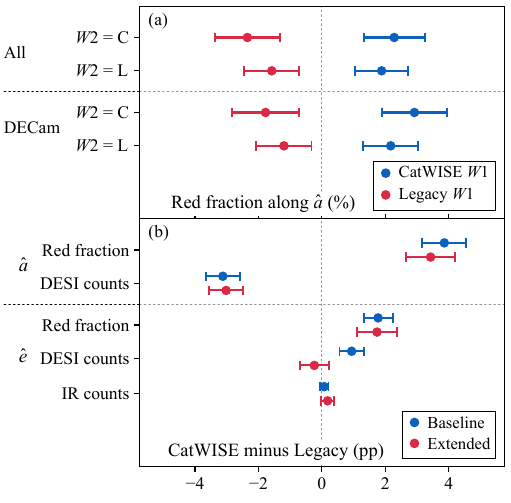}
\caption{\label{fig:pair}Photometric swaps and catalog reselection (\sect~\ref{sec:results}). (a)~Red-fraction dipole along $\ax$ on fixed DESI quasars for all four $(\wone,\wtwo)$ pairings using CatWISE \wone\ (blue) or Legacy \wone\ (red) across all overlap quasars and DECam. (b)~Paired ${\rm C}-{\rm L}$ differences ($\mathrm{pp}$) for baseline (blue) and extended (red) fits: fixed DESI red fraction and reselected DESI counts along $\ax$, and fixed red fraction, DESI counts, and $14{,}461\,\mathrm{deg}^2$ matched infrared (IR) counts along $\ex$.}
\end{figure}

Holding the $132{,}349$ shared DESI quasars fixed, we fit the fractional dipole in the red-quasar proportion ($\colr\geq1.10$), stratified by Galactic cap, optical camera, redshift, and Legacy \wone\ brightness (\sect~\ref{sec:s1}). Along $\ax$, the ${\rm C}-{\rm L}$ difference is $+3.86\pm0.69\pp$ at baseline ($\chi^2=50.83$; $+3.78\pm0.71\pp$ under common dust) and $+3.43\pm0.78\pp$ extended ($\chi^2=23.72$). Best-fit projections reverse sign whenever \wone\ switches between ${\rm C}$ ($+2.28\pm0.96\%$) and ${\rm L}$ ($-1.58\pm0.87\%$) across both the full overlap and the single-camera Dark Energy Camera (DECam) subset [\fig.~\ref{fig:pair}(a)]. Swapping one band at a time confirms that \wone\ drives the pooled and joint DECam ($+4.11\pm0.76\pp$) shifts, though northern and southern DECam caps split \wone\ and \wtwo\ differently (\tab~\ref{tab:paired}).

\begin{figure}[!t]
\centering
\includegraphics[width=\columnwidth]{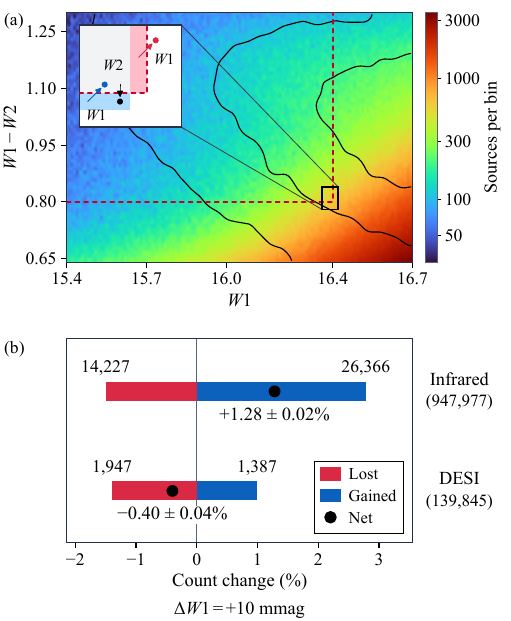}
\caption{\label{fig:bound}Selection boundaries and opposite count responses on the $14{,}461\,\mathrm{deg}^2$ matched footprint (\sects~\ref{sec:counts} and~\ref{sec:res_select}). (a)~Pre-cut infrared density in $(\wone,\colr)$ with cuts $\wone\leq16.4$ and $\colr\geq0.80$ (red dashed) and nested DESI quasar contours (black); inset shows $+\Delta\wone$ losing faint sources (pink) while admitting bluer sources (blue), and $+\Delta\wtwo$ losing sources across $\colr=0.80$. (b)~Sources lost (red), gained (blue), and net count change (black circles) under $\Delta\wone=+10\mmag$ for matched infrared ($947{,}977$) versus DESI ($139{,}845$) samples.}
\end{figure}

\subsection{Reselection in DESI and infrared counts}
\label{sec:res_select}
Applying $T$ separately to each catalog across all $973{,}907$ DESI quasars (omitting \wone\ bins; \sect~\ref{sec:s2}) reverses the sign along $\ax$: the ${\rm C}-{\rm L}$ difference in selected DESI counts is $-3.12\pm0.53\pp$ at baseline ($\chi^2=50.31$) and $-3.02\pm0.53\pp$ extended [\fig.~\ref{fig:pair}(b) and \tab~\ref{tab:s1}]. Along $\ex$, the DESI count difference drops from $+0.94\pm0.38\pp$ at baseline to $-0.24\pm0.46\pp$ extended, and the baseline vector [$4.46\pp$ toward $(300.7\degree,-22.7\degree)$] misaligns with $\ex$.

To test infrared counts without DESI targeting, we match $4{,}498{,}841$ pre-cut CatWISE detections ($8.9\leq\wone\leq16.75$, $\colr\geq0.60$ before extinction) to DR9 within $1.5''$ across $14{,}461\,\mathrm{deg}^2$ (\sect~\ref{sec:s2} and \tab~\ref{tab:s2}). Requiring an optical match removes $2.47\%$ of ${\rm C}$ selections and raises the baseline $\ex$ projection by $+0.45\pm0.07\pp$ ($+0.09\pm0.08\pp$ extended), to $+1.69\pm0.34\%$. Under common extinction, switching from ${\rm C}$ ($947{,}977$) to ${\rm L}$ ($1{,}007{,}012$; $825{,}845$ shared) adds $181{,}167$ and drops $122{,}132$ sources ($303{,}299$ changed selections), yet the paired ${\rm C}-{\rm L}$ projection along $\ex$ is only $+0.07\pm0.14\pp$ [$+1.69\pm0.34\%$ versus $+1.62\pm0.38\%$, and $+0.09\pm0.16\pp$ in DECam; \fig.~\ref{fig:pair}(b)]. Swapping thresholds separately confirms cancellation between the magnitude cut ($+0.45\pm0.17\pp$) and color cut ($-0.39\pm0.15\pp$). Extended templates give $+0.82\pm0.46\%$ and $+0.64\pm0.49\%$ (${\rm C}-{\rm L}=+0.18\pm0.20\pp$), while truncating the parent to $(16.60,0.70)$ shifts ${\rm C}-{\rm L}$ by $+0.23\pm0.10\pp$.

On this $14{,}461\,\mathrm{deg}^2$ footprint, making ${\rm C}$ \wone\ fainter by $+10\mmag$ raises matched infrared counts by $+1.28\pm0.02\%$ ($26{,}366$ gained versus $14{,}227$ lost) but lowers counts in the nested DESI subset ($139{,}845$ quasars) by $0.40\pm0.04\%$ [$1{,}387$ gained versus $1{,}947$ lost; \fig.~\ref{fig:bound}(b)], as few DESI quasars populate $\colr\simeq0.80$. Holding the $825{,}845$ shared candidates fixed gives an anticenter ${\rm C}-{\rm L}$ red-fraction dipole of $+1.94\pm0.37\pp$ ($+1.14\pm0.41\pp$ extended), and $+2.00\pm0.44\pp$ ($+1.18\pm0.49\pp$ extended; \sect~\ref{sec:s2}) on the $700{,}016$ non-DESI candidates, showing that the signal persists after excluding DESI matches.

\subsection{Measured magnitude offsets and predicted count dipoles}
\label{sec:res_direct}
Under common \textit{Planck} extinction, we fit dipoles of $\Delta W_i=W_i^{\rm C}-W_i^{\rm L}$ ($i\in\{1,2\}$) in millimagnitudes across mean $\overline{W1}\equiv(W1^{\rm C}+W1^{\rm L})/2$ bins (\sect~\ref{sec:s3}, \figs.~\ref{fig:s_maps}--\ref{fig:s_bright}, and \tab~\ref{tab:s3}). The baseline $\Delta\wone$ dipole is $12.76\pm2.73\mmag$ toward $(133.5\degree,42.6\degree)$ on the $132{,}349$ shared quasars, rising before cuts ($282{,}380$ quasars, $14<\overline{W1}<16.8$) to $23.13\pm3.62\mmag$ in $\Delta\wone$ and $10.29\pm2.45\mmag$ in $\Delta\wtwo$ ($9.48\pm2.76\mmag$ extended; $\chi^2=37.97$ baseline, $17.25$ extended). Baseline $\Delta\wone$ vectors in the bright ($14<\overline{W1}<15.5$) and near-limit ($16.3\leq\overline{W1}<16.5$) bins differ by $\chi^2=5.81$ ($p\simeq0.12$, paired refits).

\begin{figure}[!t]
\centering
\includegraphics[width=\columnwidth]{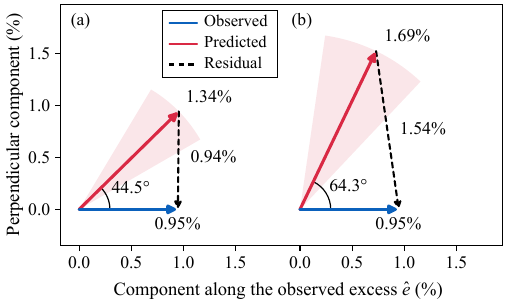}
\caption{\label{fig:vector}Baseline count-dipole predictions (red arrows) versus the observed $0.95\%$ CatWISE excess (blue arrows) and observed-minus-predicted residuals (black dashed arrows) in the plane of each pair (\sect~\ref{sec:res_direct}), from (a)~one average measured $(\Delta\wone,\Delta\wtwo)$ offset and (b)~the uniform \wone\ color-trend model. Shaded wedges show (a)~one block-jackknife standard error and (b)~the central $68\%$ of correlated Gaussian draws.}
\end{figure}

First-order threshold expansion around $m=16.4$ and $q=0.80$~\cite{ellis,takeuchiSel} (derived for our two cuts in \sect~\ref{sec:s3}) maps offset dipoles $\mm_{i,F}$ and $\mm_{i,q}$ to a ${\rm C}-{\rm L}$ count dipole,
\begin{equation}
 \dd_{\rm mag}=-A_T\mm_{1,F}+B_T(\mm_{1,q}-\mm_{2,q}),
 \label{eq:dir}
\end{equation}
with normalized infrared boundary densities $A_T=1.610$ and $B_T=2.933\,\mathrm{mag}^{-1}$: fainter ${\rm C}$ \wone\ loses sources at $\wone=16.4$ ($-A_T\mm_{1,F}$) and gains bluer sources at $\colr=0.80$ ($+B_T\mm_{1,q}$), whereas fainter \wtwo\ loses sources ($-B_T\mm_{2,q}$).

\begin{table}[!t]
\caption{\label{tab:angles}Predicted count dipoles versus the observed CatWISE excess (\sect~\ref{sec:res_direct}). Projections use the fixed baseline axis $\ex$ ($+0.56\pm0.31\%$ observed extended on $\ex$); angles use each fit's own excess ($112$ block-jackknife refits; $300{,}000$ Gaussian draws in \tab~\ref{tab:s5}).}
\centering
\small
{\setlength{\tabcolsep}{1.3pt}
\begin{tabular*}{\columnwidth}{@{\extracolsep{\fill}}lrr@{}}
\toprule
Quantity & Baseline & Extended\\
\midrule
Observed count excess (\%) & $0.95\pm0.27$ & $0.66\pm0.25$\\
\addlinespace[2pt]
\multicolumn{3}{@{}l}{\textit{Mean two-band offset dipoles ($N=282{,}380$)}}\\
\quad Predicted amplitude (\%) & $1.34\pm0.43$ & $0.60\pm0.27$\\
\quad Component along $\ex$ ($\mathrm{pp}$) & $+0.96\pm0.21$ & $+0.55\pm0.24$\\
\quad Angle from excess & $44.5\degree\pm14.5\degree$ & $34.1\degree\pm53.3\degree$\\
\addlinespace[2pt]
\multicolumn{3}{@{}l}{\textit{Offsets in separate boundary strips}}\\
\quad Predicted amplitude (\%) & $5.15\pm2.00$ & $3.30\pm2.03$\\
\quad Component along $\ex$ ($\mathrm{pp}$) & $+3.12\pm1.30$ & $+0.48\pm1.68$\\
\addlinespace[2pt]
\multicolumn{3}{@{}l}{\textit{Uniform \wone\ offset model from color trend}}\\
\quad Predicted amplitude (\%) & $1.69\pm0.32$ & $0.49\pm0.34$\\
\quad Angle from excess ($68\%$ range) & $47\degree$--$82\degree$ & $57\degree$--$123\degree$\\
\bottomrule
\end{tabular*}}
\end{table}

Using one average $(\Delta\wone,\Delta\wtwo)$ offset from all $282{,}380$ pre-cut quasars predicts $1.34\pm0.43\%$ toward $(261.1\degree,49.2\degree)$ ($\sim2\degree$ from $\uh$), matching the observed $\ex$ projection in both fits (\tab~\ref{tab:angles}) but lying $44.5\degree\pm14.5\degree$ away with a $0.94\pm0.47\%$ residual [\fig.~\ref{fig:vector}(a)]; separate boundary strips give a tail-sensitive $5.15\pm2.00\%$ (\tab~\ref{tab:s4}). On $827{,}418$ DESI matches under common extinction ($A=1.43$, $B=0.78\,\mathrm{mag}^{-1}$), strip offsets match the measured $\ax$ shift ($-2.55\pm0.59$ versus $-2.96\pm0.53\pp$, $\chi^2=1.78$). Assuming a single \wone\ offset dipole, no \wtwo\ drift, and a common intrinsic dipole across color cuts, we fit the relative dipole $\boldsymbol\gamma$ of $H$ with $T$ as exposure. With $R_j=B_j-A_j$ ($R_T=1.323$, $R_H=2.650\,\mathrm{mag}^{-1}$), the model predicts $\dd_{\rm col}=[R_T/(R_H-R_T)]\boldsymbol\gamma\simeq0.998\,\boldsymbol\gamma$. The implied \wone\ dipole ($12.74\pm2.33\mmag$) lies $45.8\degree\pm10.4\degree$ from the shared-quasar $\Delta\wone$ vector ($\chi^2=13.92$ baseline, $5.36$ extended), the predicted count dipole lies $64.3\degree\pm17.6\degree$ from $\ex$ [\fig.~\ref{fig:vector}(b)], and five-fold spatial cross-validation shows no significant improvement in held-out count predictions ($\Delta\ln{\cal L}=-12.66\pm15.45$ baseline, $+0.67\pm6.20$ extended; \tab~\ref{tab:s5}).

\section{Discussion}
\label{sec:discussion}

The inferred red-fraction dipole depends on how WISE photometry is measured: the baseline ${\rm C}-{\rm L}$ difference is $3.86\pp$ along the color-trend axis for fixed DESI quasars and $2.00\pp$ along the Galactic anticenter for non-DESI infrared candidates, while the pre-cut DESI $\Delta\wtwo$ dipole reaches $10.3\mmag$. This reduction sensitivity provides a plausible contribution to the color dependence in Ref.~\cite{panwar}: foreground and WISE depth templates suppress the $\colr\geq1.10$ anticenter excess [\fig.~\ref{fig:cuts}(c)], and differences in deblending or background estimation near Galactic stars can shift sources across the color boundary. Because ${\rm C}$ and ${\rm L}$ share most exposures, ${\rm C}-{\rm L}$ bounds pipeline sensitivity rather than total WISE systematics.

Second, making \wone\ fainter by $10\mmag$ raises matched infrared counts ($+1.28\%$) while lowering DESI quasar counts ($-0.40\%$), since few DESI quasars sit near $\colr=0.80$ [\fig.~\ref{fig:bound}(a)]. This sign reversal carries a broader lesson for precision cosmology: even a spectroscopically confirmed calibration sample can predict the wrong sign of a photometric selection effect if its source density differs near selection boundaries, so reliable calibration requires matching local boundary populations alongside overall magnitude and redshift distributions.

Compared with models of Eddington bias~\cite{oayda,land}, mask and multipole coupling~\cite{abghari,bashir,vonhausegger,williams}, and redshift dipoles~\cite{chen}, our paired tests separate pipeline sensitivity from the net count excess. Remarkably, switching reductions changes the selection status of $303{,}299$ sources across $14{,}461\,\mathrm{deg}^2$, yet the paired ${\rm C}-{\rm L}$ count-dipole projection along $\ex$ is only $+0.07\pm0.14\pp$ ($+1.62\pm0.38\%$ in ${\rm L}$ at baseline), showing that large membership turnover can coexist with a nearly unchanged dipole projection. This agreement does not establish a cosmological origin: extended templates lower matched projections to $+0.82\pm0.46\%$ and $+0.64\pm0.49\%$, optical matching shifts baseline ${\rm C}$ by $+0.45\pp$, parent truncation shifts ${\rm C}-{\rm L}$ by $+0.23\pp$, and shared WISE calibration drifts can cancel in ${\rm C}-{\rm L}$ while remaining in both count maps~\cite{secrest2025}. Future work could use \textit{Gaia} positions~\cite{gaia} and \textit{Euclid} VIS imaging~\cite{euclidvis} (as applied to structural gradients in Ref.~\cite{bhattacharya2026euclid}) as priors for multi-epoch infrared photometry to test blending and proper-motion contamination, while independent infrared data could test calibration errors common to both reductions.

Our results distinguish two observational questions central to the cosmic dipole anomaly: whether photometric selection can generate substantial color-dependent anisotropy and whether it can account for the observed number-count excess. We demonstrate the former, while the latter remains unresolved. A decisive test will require a selection model that independently predicts both the amplitude and direction of the excess, as well as its response to changes in the selection boundaries.

\begin{acknowledgments}
This research made use of the NASA/IPAC Infrared Science Archive (funded by NASA, operated by Caltech) for WISE, NEOWISE, and CatWISE2020; ESA \textit{Gaia} (DPAC); \textit{Planck}; unWISE; DESI (U.S.\ DOE Office of Science, managed by LBNL) and the DESI Legacy Imaging Surveys (DECaLS, BASS, MzLS); LSDB-distributed DESI data~\cite{lsdb}; and HEALPix software~\cite{healpix}. This research uses services or data provided by the Astro Data Lab~\cite{fitzpatrick2014noao,juneau2021jupyter}, which is part of the Community Science and Data Center (CSDC) Program of NSF NOIRLab. NOIRLab is operated by the Association of Universities for Research in Astronomy (AURA), Inc.\ under a cooperative agreement with the U.S.\ National Science Foundation. Large language model tools assisted with code development and editing; all analyses and conclusions were verified by the authors.
\end{acknowledgments}

\paragraph*{Data availability.}
CatWISE2020 and the selected quasar release~\cite{marocco,secrest}, Legacy~DR9~\cite{dey}, and DESI~DR1~\cite{desi} are public. Analysis code is available upon request.

\clearpage
\onecolumngrid
\begin{center}
{\large\bfseries Supplemental Material:\\[3pt]
Photometric Selection and the Color Dependence of the Cosmic Quasar Dipole}\\[6pt]
{\normalsize Ananya Mukherjee and Sayantan Bhattacharya}
\end{center}
\vspace{4pt}
\twocolumngrid
\raggedbottom

\setcounter{section}{0}
\setcounter{equation}{0}
\setcounter{figure}{0}
\setcounter{table}{0}
\setcounter{dbltopnumber}{3}
\renewcommand{\dbltopfraction}{0.90}
\renewcommand{\dblfloatpagefraction}{0.85}
\renewcommand{\thesection}{S\arabic{section}}
\renewcommand{\theequation}{S\arabic{equation}}
\renewcommand{\thefigure}{S\arabic{figure}}
\renewcommand{\thetable}{S\arabic{table}}
\renewcommand{\theHsection}{supp.\arabic{section}}
\renewcommand{\theHequation}{supp.\arabic{equation}}
\renewcommand{\theHfigure}{supp.\arabic{figure}}
\renewcommand{\theHtable}{supp.\arabic{table}}

\section{Dipole Estimators, Kinematic Subtraction, and Covariance}
\label{sec:s1}

HEALPix divides the sphere into $12\nside^2$ equal-area pixels~\cite{healpix}; our Galactic \texttt{RING} mask at $\nside=64$ ($0.84\,\mathrm{deg}^2$ per pixel) imposes Galactic latitude $|b|>30.85\degree$, reddening $E(B-V)\leq0.15$~\cite{sfd}, and circular exclusions padded by $0.85\degree$ around published bright-source and galaxy zones~\cite{secrest}, retaining $21{,}792$ pixels ($44.34\%$ of the sky). In \eq.~(\ref{eq:counts}), the baseline template vector ${\boldsymbol x}_p$ contains an intercept and absolute ecliptic latitude $|\beta_p|$; the extended fit adds $E(B-V)$, $\log_{10}\max(1,n_{\rm stars})$ from \textit{Gaia}~DR4~\cite{mukherjee2026}, and two $6\degree$ Gaussian-smoothed log-noise maps built from $130$-neighbor local \wone\ and \wtwo\ flux errors across $1{,}409$ five-year unWISE (\texttt{neo5}) fields~\cite{unwise,meisner2019}.

For Solar System speed $v=369.82\,{\rm km\,s^{-1}}$ toward Galactic $(264.021\degree,48.253\degree)$~\cite{planck} and power-law flux density $F_\nu\propto\nu^\alpha$ with a common spectral slope $\alpha_i$ across both WISE bands for source $i$, the first-order kinematic dipole amplitude~\cite{ellis} for magnitude limit $m=16.4$ in selection $j\in\{T,H\}$ is
\begin{equation}
 K_j=\frac{v}{c}\left[2+\frac{2.5}{\ln 10}\,
 \frac{\sum_{i\in\mathcal{E}_j}(1-\alpha_i)}{2hN_j}\right],
 \label{eq:s_kin}
\end{equation}
where $N_j$ is the selected count and $\mathcal{E}_j$ is the subset within half-width $h=0.02\,\mathrm{mag}$ of $m$, giving $(K_T,K_H)=(0.7024\%,0.6966\%)$ from published \wone\ indices~\cite{secrest}. When spectral slopes differ between bands, the color boundary can also contribute to $K_j$~\cite{takeuchiSel,leeWISE}; conditional fractions omit kinematic subtraction because common density modulations cancel.

For DESI~DR1 quasars~\cite{ross,desi} (matched within $1.5''$ by \texttt{TARGETID}, combined clustering weight $w_i$, Galactic cap, and optical camera \texttt{PHOTSYS}; all $158{,}281$ union quasars have optical morphology \texttt{PSF}), positive DR9 forced WISE fluxes $f_{b,i}$ (nanomaggies, band $b\in\{1,2\}$) convert from AB to Vega magnitudes via $W_{b,i}^{\rm L}=22.5-2.5\log_{10}f_{b,i}-\Delta m_b-A_{b,i}^{\rm L}$ with AB-to-Vega offsets $\Delta m=(2.699,3.339)$, native extinctions $A_i^{\rm L}=(0.184,0.113)E_{\rm SFD}(i)$~\cite{sfd} and $A_i^{\rm C}=(0.1209,0.0806)E_{\rm Planck}(i)$~\cite{secrest,dust}, and $A_i^{\rm L}\to A_i^{\rm C}$ under common extinction. For band sources $A,B\in\{{\rm C},{\rm L}\}$ and indicator $\mathbf{1}(\cdot)\in\{0,1\}$, binary outcomes $y_i=\mathbf{1}(W1_i^A-W2_i^B\geq1.10)$ on the $132{,}349$ shared quasars and $y_i=\mathbf{1}(9\leq W1_i^A\leq16.4,\,W1_i^A-W2_i^B\geq0.80)$ on all $973{,}907$ DESI quasars satisfy the profiled score equation
\begin{align}
 \mu_i&=w_i\exp(a_{s(i)}+{\boldsymbol x}_i^{\mathsf T}\boldsymbol\eta+\nh_i\cdot\boldsymbol g_{AB}),\nonumber\\
 &\sum_i\boldsymbol z_i(w_i y_i-\mu_i)=\boldsymbol 0,
 \label{eq:s_rate}
\end{align}
where $\mu_i$ is the expected weighted rate at direction $\nh_i$, $a_{s(i)}$ normalizes each stratum $s(i)$ of cap, camera, and $\Delta z=0.1$ redshift bin (plus Legacy \wone\ edges at $14.5,15.0,15.3,15.6,15.9,16.15,16.27\,\mathrm{mag}$ for the fixed-quasar fit), ${\boldsymbol x}_i$ contains nonconstant sky templates, $\boldsymbol g_{AB}$ is the fitted fractional dipole vector, and $\boldsymbol z_i$ stacks stratum indicators, ${\boldsymbol x}_i$, and $\nh_i$. Per-band contributions are $\boldsymbol s_1=\tfrac12(\boldsymbol g_{\rm CC}+\boldsymbol g_{\rm CL}-\boldsymbol g_{\rm LC}-\boldsymbol g_{\rm LL})$ and $\boldsymbol s_2=\tfrac12(\boldsymbol g_{\rm CC}-\boldsymbol g_{\rm CL}+\boldsymbol g_{\rm LC}-\boldsymbol g_{\rm LL})$. Varying the \wone\ binning or extinction prescription gives projections of $+3.78$ to $+3.91\pp$ at baseline and $+3.38$ to $+3.48\pp$ with extended templates; each change is less than $0.09\pp$ relative to the corresponding fiducial fit.

Grouping pixels into $B$ occupied $\nside=4$ sky blocks ($\simeq215\,\mathrm{deg}^2$), leave-one-out block estimates $\boldsymbol s_{-b}$ with mean $\bar{\boldsymbol s}$ and paired DESI linear block-influence differences $\boldsymbol h_b=\boldsymbol h_b^{\rm C}-\boldsymbol h_b^{\rm L}$ define the covariance matrices
\begin{equation}
 \mathbf{V}_{\rm jk}=\frac{B-1}{B}\sum_{b=1}^B(\boldsymbol s_{-b}-\bar{\boldsymbol s})(\boldsymbol s_{-b}-\bar{\boldsymbol s})^{\mathsf T},\quad
 \mathbf{V}_{\rm inf}=\sum_{b=1}^{B_{\rm D}}\boldsymbol h_b\boldsymbol h_b^{\mathsf T},
 \label{eq:s_cov}
\end{equation}
with $B=112$ for all-sky counts, $B=101$ ($84$ DECam) for shared DR9 counts, and $B_{\rm D}=74$ for DESI regressions (where full block-jackknife refits give $0.75\pp$ and $0.58\pp$ versus $0.69\pp$ and $0.53\pp$ from $\mathbf{V}_{\rm inf}$). These spatial covariances exclude cosmic variance and coherent all-sky calibration drifts.

\begin{table*}[t]
\caption{\label{tab:s1}Dipoles of DESI quasars passing the standard selection ($\%$) and ${\rm C}-{\rm L}$ decomposition ($\mathrm{pp}$) across the full $973{,}907$-quasar DESI sample (\sect~\ref{sec:s2}). Letters denote the catalog supplying $(\wone,\wtwo)$ across $827{,}418$ two-band matches ($526$ ${\rm L}$-selected quasars lack a pre-cut ${\rm C}$ match). Unit weights give $-2.78\pm0.51\pp$ along $\ax$, optical $r$-band bins ($19,20,21,22\,\mathrm{mag}$) give $-3.19\pm0.53\pp$, and redshift slices $(0.8,1.1,1.7,2.4,3.5)$ give $-1.09\pm0.98$, $-3.49\pm0.68$, $-5.52\pm1.20$, and $-3.15\pm2.71\pp$.}
\centering
\small
\begin{minipage}{0.88\textwidth}
\begin{tabular*}{\textwidth}{@{\extracolsep{\fill}}lrrrrr@{}}
\toprule
 & & \multicolumn{2}{c}{Baseline} & Extended & Baseline\\
Pairing or decomposition term & $N$ & Along $\ax$ & Along $\ex$ & Along $\ax$ & $\chi^2$\\
\midrule
CC & $146{,}902$ & $-1.19\pm1.16$ & $+1.48\pm0.97$ & $-0.92\pm1.30$ & $4.75$\\
CL & $141{,}552$ & $-0.04\pm1.20$ & $+1.20\pm0.98$ & $-0.01\pm1.35$ & $3.22$\\
LC & $141{,}044$ & $+1.33\pm1.21$ & $+0.83\pm0.93$ & $+1.54\pm1.39$ & $3.57$\\
LL & $143{,}149$ & $+1.93\pm1.24$ & $+0.55\pm1.02$ & $+2.13\pm1.36$ & $3.46$\\
\midrule
Contribution from $\wone$ & --- & $-2.25\pm0.42$ & $+0.65\pm0.30$ & $-2.30\pm0.47$ & $38.55$\\
Contribution from $\wtwo$ & --- & $-0.88\pm0.26$ & $+0.28\pm0.16$ & $-0.75\pm0.25$ & $15.77$\\
Photometric difference ($\mathrm{CC}-\mathrm{LL}$) & --- & $-3.13\pm0.55$ & $+0.94\pm0.38$ & $-3.05\pm0.56$ & $46.60$\\
Two-band counterpart requirement & --- & $+0.03\pm0.07$ & $+0.03\pm0.05$ & $+0.05\pm0.06$ & $2.34$\\
Published membership tie & --- & $-0.02\pm0.04$ & $-0.03\pm0.02$ & $-0.02\pm0.04$ & $2.43$\\
\midrule
Total catalog difference & --- & $-3.12\pm0.53$ & $+0.94\pm0.38$ & $-3.02\pm0.53$ & $50.31$\\
\bottomrule
\end{tabular*}
\end{minipage}
\end{table*}

\begin{table*}[t]
\caption{\label{tab:s2}Kinematic-subtracted count dipoles across the $14{,}461\,\mathrm{deg}^2$ shared DR9 footprint ($10{,}968\,\mathrm{deg}^2$ in DECam; \sect~\ref{sec:s2}). ``Raw C'' retains $23{,}979$ ($2.467\pm0.075\%$) optically unmatched ${\rm C}$ selections; matched rows share $1.5''$ DR9 counterparts under common \textit{Planck} extinction ($95\%$ baseline ${\rm C}-{\rm L}$ interval $-0.20$ to $+0.34\pp$; native dust gives $+0.10\pm0.14\pp$; $1.0''$ matching gives $+0.05\pm0.14\pp$). For ${\rm C}-{\rm L}$ rows, amplitudes are in $\mathrm{pp}$.}
\centering
\small
\begin{minipage}{0.99\textwidth}
{\setlength{\tabcolsep}{2.2pt}
\begin{tabular*}{\textwidth}{@{\extracolsep{\fill}}llrrrrrrr@{}}
\toprule
Model / footprint & Selection & $N$ & $K$ (\%) & Amplitude (\%) & $(l,b)$ & Along $\ax$ ($\mathrm{pp}$) & Along $\ex$ ($\mathrm{pp}$) & $\chi^2$\\
\midrule
Baseline, all & Raw C & $971{,}956$ & $0.702$ & $1.27\pm0.32$ & $(236.2\degree,3.6\degree)$ & $+0.41\pm0.44$ & $+1.24\pm0.31$ & $16.58$\\
 & Matched C & $947{,}977$ & $0.680$ & $2.17\pm0.42$ & $(257.4\degree,-14.6\degree)$ & $-0.15\pm0.45$ & $+1.69\pm0.34$ & $37.48$\\
 & Matched L & $1{,}007{,}012$ & $0.684$ & $2.27\pm0.45$ & $(259.9\degree,-20.2\degree)$ & $-0.27\pm0.48$ & $+1.62\pm0.38$ & $33.23$\\
 & Matched ${\rm C}-{\rm L}$ & --- & --- & $0.26\pm0.15$ & $(152.2\degree,67.6\degree)$ & $+0.12\pm0.21$ & $+0.07\pm0.14$ & $5.56$\\
\addlinespace[2pt]
Extended, all & Raw C & $971{,}956$ & $0.702$ & $0.76\pm0.40$ & $(229.5\degree,29.7\degree)$ & $+0.32\pm0.52$ & $+0.73\pm0.45$ & $5.90$\\
 & Matched C & $947{,}977$ & $0.680$ & $1.18\pm0.56$ & $(270.2\degree,-10.2\degree)$ & $-0.33\pm0.54$ & $+0.82\pm0.46$ & $4.63$\\
 & Matched L & $1{,}007{,}012$ & $0.684$ & $1.39\pm0.63$ & $(285.1\degree,-18.4\degree)$ & $-0.71\pm0.60$ & $+0.64\pm0.49$ & $5.47$\\
 & Matched ${\rm C}-{\rm L}$ & --- & --- & $0.43\pm0.26$ & $(161.7\degree,32.9\degree)$ & $+0.38\pm0.29$ & $+0.18\pm0.20$ & $5.88$\\
\addlinespace[2pt]
Baseline, DECam & Matched ${\rm C}-{\rm L}$ & --- & --- & $0.33\pm0.22$ & $(149.6\degree,47.0\degree)$ & $+0.24\pm0.23$ & $+0.09\pm0.16$ & $5.29$\\
Extended, DECam & Matched ${\rm C}-{\rm L}$ & --- & --- & $0.53\pm0.31$ & $(175.2\degree,24.5\degree)$ & $+0.50\pm0.34$ & $+0.32\pm0.22$ & $6.74$\\
\bottomrule
\end{tabular*}}
\end{minipage}
\end{table*}

\section{Selection Decomposition and Shared-Footprint Count Tests}
\label{sec:s2}

On the $973{,}907$-quasar DESI sample, published ${\rm C}$ and ${\rm L}$ selections share $132{,}349$ quasars, exclude $815{,}626$ in common, and differ on $25{,}932$. Retrieving stationary CatWISE2020 photometry within $1.5''$ of all DESI positions decomposes the total catalog difference into $(\boldsymbol g_{\rm C,pub}-\boldsymbol g_{\rm CC})+(\boldsymbol g_{\rm CC}-\boldsymbol g_{\rm LL})+(\boldsymbol g_{\rm LL}-\boldsymbol g_{\rm L,all})$, separating published-membership and two-band counterpart ties from the photometric difference $\boldsymbol g_{\rm CC}-\boldsymbol g_{\rm LL}$ (\tab~\ref{tab:s1}).

Intersecting our mask with DR9 randoms ($2{,}500\,\mathrm{deg}^{-2}$) and requiring single-camera pixels, full $\nside=512$ subpixel occupancy, $\geq90\%$ nominal random density in each pixel and neighbor, $\geq99\%$ joint $grz$ plus WISE coverage, and $\geq99.5\%$ coverage in at least one optical band plus WISE defines a $14{,}461.0\,\mathrm{deg}^2$ shared window ($17{,}230$ pixels, one intercept per optical camera; $10{,}967.9\,\mathrm{deg}^2$ in DECam). Matching all $4{,}498{,}841$ CatWISE2020 detections with uncorrected $8.9\leq\wone\leq16.75$ and $\colr\geq0.60$ yields $4{,}073{,}935$ primary DR9 counterparts within $1.5''$ (\tab~\ref{tab:s2}, using color-estimated $\alpha_i$ at $h=0.05\,\mathrm{mag}$ per block; $h=0.02\,\mathrm{mag}$ shifts ${\rm C}-{\rm L}$ by $<0.001\pp$). Varying the catalog supplying the magnitude cut and color cut separately decomposes baseline ${\rm C}-{\rm L}=+0.073\pm0.137\pp$ along $\ex$ into $+0.450\pm0.166\pp$ (magnitude cut), $-0.386\pm0.153\pp$ (color cut), $+0.006\pm0.016\pp$ ($18{,}986$ matches lacking two usable ${\rm L}$ fluxes), and $+0.003\pp$ ($\Delta K$), with $+0.350\pm0.185$ and $-0.286\pm0.190\pp$ in the extended fit. Adding $+10\mmag$ to ${\rm C}$ \wone\ shifts matched infrared counts from $947{,}977$ to $960{,}116$ ($+1.281\pm0.021\%$) and DESI matches from $139{,}845$ to $139{,}285$ ($-0.400\pm0.035\%$), a $+1.681\pm0.036\pp$ contrast.

For the $825{,}845$ shared candidates passing $T$ in both catalogs ($366{,}445$ in ${\rm C}$ and $423{,}762$ in ${\rm L}$ with $\colr\geq1.10$), fitting pixel red counts with shared counts as exposure gives a ${\rm C}-{\rm L}$ fractional dipole difference along the Galactic anticenter of $+1.94\pm0.37\pp$ ($+1.14\pm0.41\pp$ extended; $+1.93\pm0.37\pp$ with $\overline{W1}$ bins; $+1.82\pm0.41\pp$ in DECam), and $+2.00\pm0.44\pp$ ($+1.18\pm0.49\pp$ extended) on the $700{,}016$ candidates remaining after removing all DESI quasar matches. Reselecting counts independently at $\colr\geq1.10$ versus $0.80$ shifts the anticenter ${\rm C}-{\rm L}$ count dipole by $+1.45\pm0.30\pp$ ($+0.75\pm0.40\pp$ extended).

\section{Boundary-Response Derivation, Magnitude Maps, and Cross-Validation}
\label{sec:s3}

\begin{figure*}[t]
\centering
\includegraphics[width=\textwidth]{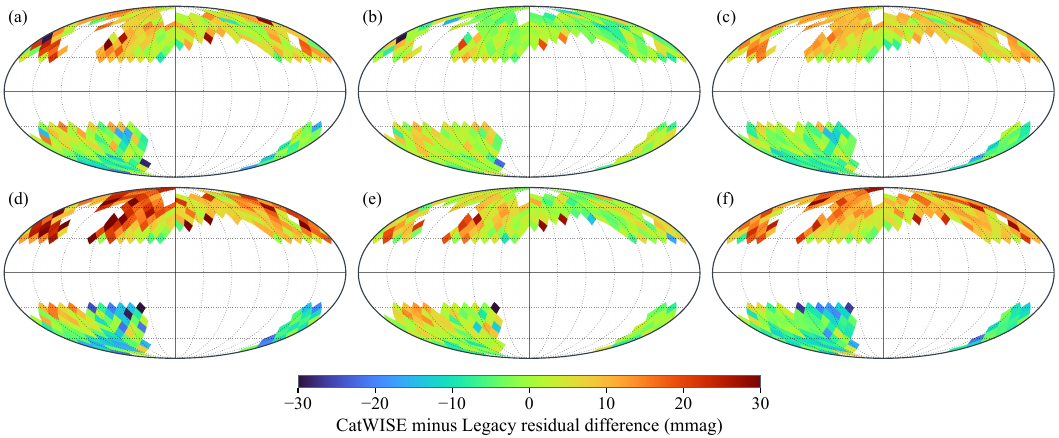}
\caption{\label{fig:s_maps}Galactic Mollweide maps of ${\rm C}-{\rm L}$ magnitude residuals after removing stratum means and ecliptic scan trends while retaining the fitted dipole (\sect~\ref{sec:s3}). Panels show (a)~$\Delta\wone$, (b)~$\Delta\wtwo$, and (c)~$\Delta(\colr)$ for the $132{,}349$ shared quasars, and (d)--(f) the same differences for the $282{,}380$ matched quasars before selection cuts, averaged in $\nside=8$ cells with $\geq50$ quasars (Galactic longitude increasing left).}
\end{figure*}

\begin{figure}[!t]
\centering
\includegraphics[width=\columnwidth]{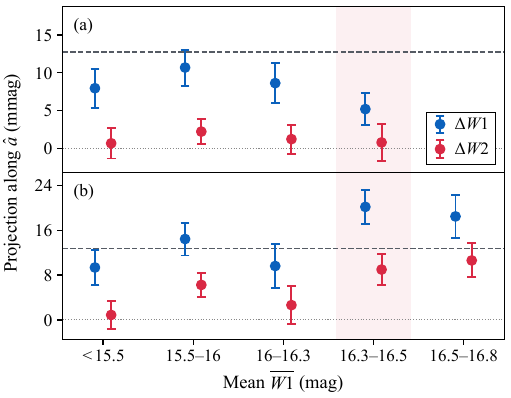}
\caption{\label{fig:s_bright}Direct ${\rm C}-{\rm L}$ magnitude differences projected along $\ax$ in bins of mean $\overline{W1}$ (\sect~\ref{sec:s3}) for (a)~the $132{,}349$ shared quasars and (b)~the $282{,}380$ matched quasars before cuts. The dashed line marks the uniform \wone\ model ($12.74\mmag$); shading marks the bin containing $\wone=16.4$.}
\end{figure}

Direct magnitude differences $\Delta W_i=W_i^{\rm C}-W_i^{\rm L}$ ($i\in\{1,2\}$) are fitted by weighted linear regression with the same strata and mean $\overline{W1}$ bins including $16.5\,\mathrm{mag}$ (\figs.~\ref{fig:s_maps}--\ref{fig:s_bright} and \tab~\ref{tab:s3}). Let $n(W_1,c)$ denote the sky-averaged joint density in Legacy magnitude $W_1=W_1^{\rm L}$ and color $c=W_1^{\rm L}-W_2^{\rm L}$. In direction $\nh$, CatWISE cuts $W_1^{\rm C}\leq m$ and $W_1^{\rm C}-W_2^{\rm C}\geq q$ map to $W_1\leq m-\Delta W_1(\nh)$ and $c\geq q-[\Delta W_1(\nh)-\Delta W_2(\nh)]$; expanding the cumulative selected count $N_{\rm C}(\nh)$ to first order in $\Delta W_i(\nh)=\mm_i\cdot\nh$ (neglecting the bright $\wone=9$ edge) gives
\begin{equation}
 \frac{N_{\rm C}(\nh)-N_{\rm L}}{N_{\rm L}}
 = \bigl[-A_j\mm_{1,F}+B_j(\mm_{1,q}-\mm_{2,q})\bigr]\cdot\nh,
 \label{eq:s_expand}
\end{equation}
yielding \eq.~(\ref{eq:dir}). Here, the finite-difference boundary densities
\begin{align}
 A_j&=\frac{N_{\rm pub}(|\wone-m|\leq h,\,\colr\geq q)}{2hN_{{\rm pub},j}},\nonumber\\
 B_j&=\frac{N_{\rm tile}(9\leq\wone\leq m,\,|\colr-q|\leq h)}{2hN_{{\rm tile},j}},
 \label{eq:s_ab}
\end{align}
are evaluated at $h=0.02\,\mathrm{mag}$ from the masked catalog ($N_{{\rm pub},j}$) and $999$ pre-cut WISE tiles ($N_{{\rm tile},j}$), giving $(A_T,B_T)=(1.6101,2.9334)\,\mathrm{mag}^{-1}$ and $(A_H,B_H)=(1.1846,3.8344)\,\mathrm{mag}^{-1}$. Separate-strip predictions across strip half-widths and five-fold spatial cross-validation of the uniform \wone\ model $\dd_{\rm col}$ (withholding whole $\nside=4$ blocks per test fold while refitting $A_j$, $B_j$, $K_T$, $\boldsymbol\gamma$, and $\boldsymbol\eta_T$ on the remaining four folds) are reported in \tabs~\ref{tab:s4} and~\ref{tab:s5}.

\begin{table*}[t]
\caption{\label{tab:s3}Direct ${\rm C}-{\rm L}$ magnitude dipoles ($\mathrm{mmag}$) under common \textit{Planck} extinction (\sect~\ref{sec:s3}). Native extinction on the shared selection gives a baseline \wone\ dipole of $14.36\pm3.15\mmag$ toward $(131.3\degree,40.7\degree)$ ($+10.03\pm1.83\mmag$ along $\ax$); full block-jackknife refits give $2.98\mmag$ uncertainty on the shared \wone\ amplitude.}
\centering
\small
\begin{minipage}{0.88\textwidth}
\begin{tabular*}{\textwidth}{@{\extracolsep{\fill}}lllrrrr@{}}
\toprule
Sample & Templates & Band & $N$ & Amplitude & $(l,b)$ & Along $\ax$\\
\midrule
Shared selection & Baseline & $\wone$ & $132{,}349$ & $12.76\pm2.73$ & $(133.5\degree,42.6\degree)$ & $+8.91\pm1.58$\\
 & & $\wtwo$ & & $2.92\pm1.21$ & $(108.2\degree,-17.8\degree)$ & $+1.42\pm1.26$\\
 & & $\colr$ & & $11.82\pm2.06$ & $(143.3\degree,53.8\degree)$ & $+7.49\pm1.19$\\
Shared selection & Extended & $\wone$ & $132{,}349$ & $12.46\pm3.09$ & $(141.0\degree,53.4\degree)$ & $+7.84\pm1.57$\\
 & & $\wtwo$ & & $2.50\pm2.02$ & $(127.8\degree,54.9\degree)$ & $+1.36\pm1.16$\\
 & & $\colr$ & & $9.99\pm2.16$ & $(144.2\degree,52.8\degree)$ & $+6.47\pm1.19$\\
\addlinespace[2pt]
Before selection cuts & Baseline & $\wone$ & $282{,}380$ & $23.13\pm3.62$ & $(131.5\degree,45.7\degree)$ & $+15.20\pm2.04$\\
 & & $\wtwo$ & & $10.29\pm2.45$ & $(117.4\degree,22.9\degree)$ & $+6.81\pm1.74$\\
 & & $\colr$ & & $14.53\pm2.49$ & $(149.8\degree,59.7\degree)$ & $+8.39\pm1.26$\\
Before selection cuts & Extended & $\wone$ & $282{,}380$ & $19.07\pm3.95$ & $(126.2\degree,40.9\degree)$ & $+12.55\pm2.37$\\
 & & $\wtwo$ & & $9.48\pm2.76$ & $(114.5\degree,33.8\degree)$ & $+5.56\pm1.96$\\
 & & $\colr$ & & $9.98\pm2.09$ & $(139.7\degree,46.2\degree)$ & $+6.99\pm1.12$\\
\bottomrule
\end{tabular*}
\end{minipage}
\end{table*}

\begin{table*}[t]
\caption{\label{tab:s4}Count dipoles predicted from measured magnitude offsets across boundary strip half-widths (\sect~\ref{sec:s3}), referring to $|\overline{\wone}-16.4|$ ($41{,}530$ quasars at $0.10\,\mathrm{mag}$; $\Delta\wone$ along $\ax$ of $+19.43\pm3.28\mmag$) and $|\overline{\colr}-0.80|$ ($11{,}384$ quasars at $0.05\,\mathrm{mag}$; $\Delta(\colr)$ along $\ax$ of $+2.77\pm3.83\mmag$). Because $18.2\%$ of flux-edge and $24.2\%$ of color-edge quasars exceed $\pm150\mmag$ from a band median, band-by-band clipping at $\pm150\mmag$ lowers the $(0.10,0.05)$ baseline amplitude to $3.17\%$; $1.0''$ and $0.75''$ match radii give $4.35\%$ and $4.47\%$.}
\centering
\small
\begin{minipage}{0.88\textwidth}
\begin{tabular*}{\textwidth}{@{\extracolsep{\fill}}llrrrrr@{}}
\toprule
Templates & Strip half-widths ($\mathrm{mag}$) & Amplitude (\%) & $(l,b)$ & Along $\ax$ ($\mathrm{pp}$) & Along $\ex$ ($\mathrm{pp}$) & $\chi^2$\\
\midrule
Baseline & One average offset & $1.34\pm0.43$ & $(261.1\degree,49.2\degree)$ & $+0.01\pm0.37$ & $+0.96\pm0.21$ & $21.87$\\
 & $0.10,\,0.05$ & $5.15\pm2.00$ & $(283.9\degree,12.3\degree)$ & $-2.32\pm1.52$ & $+3.12\pm1.30$ & $9.88$\\
 & $0.05,\,0.025$ & $6.28\pm2.70$ & $(278.9\degree,-12.6\degree)$ & $-2.64\pm2.06$ & $+3.62\pm2.04$ & $6.49$\\
 & $0.20,\,0.10$ & $4.14\pm1.83$ & $(285.1\degree,25.8\degree)$ & $-1.67\pm1.03$ & $+2.47\pm1.06$ & $8.60$\\
\addlinespace[2pt]
Extended & One average offset & $0.60\pm0.27$ & $(253.0\degree,10.0\degree)$ & $+0.03\pm0.38$ & $+0.55\pm0.24$ & $6.11$\\
 & $0.10,\,0.05$ & $3.30\pm2.03$ & $(309.1\degree,-9.2\degree)$ & $-2.69\pm1.68$ & $+0.48\pm1.68$ & $2.78$\\
 & $0.05,\,0.025$ & $5.45\pm4.51$ & $(294.8\degree,-51.5\degree)$ & $-2.63\pm2.46$ & $+0.45\pm2.53$ & $2.27$\\
 & $0.20,\,0.10$ & $2.85\pm1.52$ & $(320.8\degree,-27.2\degree)$ & $-2.44\pm1.09$ & $-0.33\pm1.46$ & $5.17$\\
\bottomrule
\end{tabular*}
\end{minipage}
\end{table*}

\begin{table*}[t]
\caption{\label{tab:s5}Angular separation and five-fold spatial cross-validation ($\Delta\ln{\cal L}$) for the uniform \wone\ offset model $\dd_{\rm col}$ (\sect~\ref{sec:s3}). Angular intervals use $300{,}000$ correlated $6\times6$ Gaussian draws (medians $65.0\degree$ and $93.1\degree$). ``Shape-only'' conditions on the held-out fold total via a multinomial score; individual test-fold $\Delta\ln{\cal L}$ values across Folds $1$--$5$ are $(-4.94,-0.41,-3.68,-1.22,-2.41)$ at baseline and $(-1.43,+1.19,-1.44,+0.71,+1.64)$ extended. Noiseless $0$ and $\pm0.01\,\mathrm{mag}$ \wone\ injections recover imposed dipoles to numerical precision.}
\centering
\small
\begin{minipage}{0.95\textwidth}
\begin{tabular*}{\textwidth}{@{\extracolsep{\fill}}lrrrrr@{}}
\toprule
Templates & $\angle(\dd_T,\dd_{\rm col})$ ($\mathrm{deg}$) & Central $68\%$ ($95\%$) ($\mathrm{deg}$) & Total $\Delta\ln{\cal L}$ & Shape-only $\Delta\ln{\cal L}$ & Per-fold $\Delta\ln{\cal L}$ range\\
\midrule
Baseline & $64.3\pm17.6$ & $46.7$--$81.8$ ($27.0$--$97.8$) & $-12.66\pm15.45$ & $-12.21\pm15.30$ & $-4.94$ to $-0.41$\\
Extended & $90.1\pm41.3$ & $57.0$--$123.4$ ($25.8$--$147.3$) & $+0.67\pm6.20$ & $+0.38\pm6.36$ & $-1.44$ to $+1.64$\\
\bottomrule
\end{tabular*}
\end{minipage}
\end{table*}

\end{document}